\documentclass{JFM-arxiv}

\usepackage{natbib}
\usepackage{hyperref}

\usepackage{cleveref}
\crefname{section}{section}{sections}
\crefname{subsection}{subsection}{subsections}
\crefname{figure}{figure}{figures}
\crefname{table}{table}{tables}
\crefname{equation}{}{}
\Crefname{section}{Section}{Sections}
\Crefname{subsection}{Subsection}{Subsections}
\Crefname{figure}{Figure}{Figures}
\Crefname{table}{Table}{Tables}

\newcommand{\R}{\mathbb{R}}
\newcommand{\Sym}{\mathbb{S}}
\newcommand{\bu}{\mathbf{u}}
\newcommand{\bx}{\mathbf{x}}
\newcommand{\bQ}{\mathbf{Q}}
\newcommand{\bL}{\mathbf{L}}
\newcommand{\mc}{\boldsymbol{\mathsf{c}}}
\newcommand{\mC}{\boldsymbol{\mathsf{C}}}
\newcommand{\mI}{\boldsymbol{\mathsf{I}}}
\newcommand{\mQ}{\boldsymbol{\mathsf{Q}}}
\newcommand{\mL}{\boldsymbol{\mathsf{L}}}
\newcommand{\dx}{\mathrm{d}\bx}
\newcommand{\ddt}{\frac{\mathrm{d}}{\mathrm{d}t}}
\newcommand{\tr}{\text{tr}}
\newcommand{\cE}{\mathcal{E}}
\newcommand{\Wi}{\mbox{\textit{Wi}}}
\newcommand{\ov}{\overline}
\newcommand{\LV}{\mathcal{L}V}

\lefttitle{D.\ Goluskin}
\righttitle{Journal of Fluid Mechanics}

\title{How dissipative can Oldroyd-B?}

\author{David Goluskin}
\affiliation{Department of Mathematics and Statistics, University of Victoria, Victoria, BC, V8P 5C2, Canada}
\corresau{\email{goluskin@uvic.ca}}

\begin{document}
\maketitle

\begin{abstract}
\noindent 
A mathematical approach called the background method has been used to derive bounds on turbulent averages in a number of fluid models governed by the Navier--Stokes or Boussinesq equations. For the first time, \citeauthor{Chen_2026} (J.\ Fluid Mech., vol.\ 1038, 2026, A29) have extended this approach to a viscoelastic model, where the conformation tensor brings new difficulties but also new flexibility in the method. They obtain bounds on mean dissipation in a regime of strong inertial turbulence with weak viscoelasticity. This raises the open challenge of treating strongly viscoelastic fluids, where the mathematical impediment resembles the impediment to surpassing the energy method in stability analysis.
\end{abstract}

A common objective in the study of turbulent flows is to predict spatiotemporal averages of key quantities. At parameter values that are not accessible to experiments, and where the dynamics are too high-dimensional to resolve in simulations, theory is typically lacking to predict turbulent averages precisely---in a sense, this is the `problem of turbulence'. It is easier, but often still hard, to determine how mean quantities scale in asymptotic parameter limits where the flow becomes increasingly turbulent. For instance, in a flow parameterized by a Reynolds number $\Rey$, which is inversely proportional to viscosity, some turbulent averages scale asymptotically like $\Rey^\alpha$ for certain $\alpha$ whose values one can seek.

There are three main approaches to predicting asymptotic parameter-dependence of turbulent averages, and they are complementary. The first is to extrapolate values from experiments or simulations. This relies on having data in a nearly asymptotic regime, which is often not clear from the data itself. The second is to make heuristic scaling arguments that rely on additional assumptions. The third is to mathematically deduce parameter-dependent bounds on mean quantities from the governing equations. For models involving the fully nonlinear Navier--Stokes equations, the primary way to derive such bounds is a mathematical approach called the background method \citep{Fantuzzi_2022b}. The first such result was an upper bound on dissipation in plane Couette flow of Newtonian fluids \citep{Doering1992}, which \citet{Chen_2026} have recently extended to fluids with Oldroyd-B viscoelasticity.

The bounds on dissipation derived by \citeauthor{Chen_2026} are the first application of the background method to viscoelastic fluids. The Newtonian case is parametrized by $\Rey$ alone, while Oldroyd-B fluids also require the Weissenberg number $\Wi>0$, which is the ratio of polymer relaxation time to the imposed shear timescale, and the solvent-to-total viscosity ratio $\beta\in(0,1]$. In addition to the large-$\Rey$ limit of inertial turbulence, the viscoelastic case allows for elastic turbulence, as in the large-$\Wi$ limit. The bounds derived by \citeauthor{Chen_2026} apply in a region of the $(\Rey,\Wi,\beta)$ parameter space that admits inertial but not elastic turbulence: their bounds apply as $\Rey\to\infty$ if viscoelastic effects simultaneously weaken to maintain $\Wi/\beta\le O(\Rey^{-1})$. In most configurations with Newtonian fluids, the background method yields bounds for all parameter values, and the challenge is to make these bounds as sharp as possible. Oldroyd-B fluids present new obstacles, and the progress of \citeauthor{Chen_2026} is also an impetus for future work in the strongly viscoelastic regime, on which I speculate later.

Evolution equations for Oldroyd-B fluids can be written in terms of a dimensionless velocity field $\bu(\bx,t)$, pressure $p(\bx,t)$, and conformation tensor $\mc(\bx,t)$. The \mbox{3-D} velocity field is incompressible, and the conformation tensor is a positive definite symmetric $3\times3$ matrix---i.e., $\nabla\bcdot\bu=0$ and $\mc\in\Sym^3_{++}$. The evolution equations from \cite{Chen_2026} can be written as
\begin{align}
\label{eq: model}
\frac{\partial\bu}{\partial t} &= 
\underbrace{-(\bu\bcdot\nabla) \bu}_{\bQ} + 
\underbrace{\tfrac{\beta}{\Rey}\nabla^2\bu+\tfrac{1-\beta}{\Rey\Wi} \nabla\bcdot\mc}_{\bL} - \nabla p, &
\frac{\partial\mc}{\partial t} &= 
\underbrace{-(\bu\bcdot\nabla)\mc + 2(\mc\nabla \bu)_s}_{\mQ} + 
\underbrace{\tfrac{1}{\Wi}(\mI-\mc)}_{\mL},
\end{align}
where $\mI$ is the identity matrix, and $(\mc\nabla \bu)_s$ denotes the symmetric part of the matrix product of $\mc$ and $\nabla\bu$. All terms in the vector $\bQ$ and tensor $\mQ$ are jointly quadratic in $(\bu,\mc)$, while all terms in the vector $\bL$ and tensor $\mL$ are linear (or affine). The $\nabla p$ term acts to project $\bQ$ and $\bL$ onto their divergence-free parts; it can be seen as a nonlocal function of $(\bu,\mc)$ with quadratic and linear terms. For plane Couette flow, the dimensionless domain $\Omega$ with coordinate $\bx$ is periodic in the streamwise ($x_1$) and spanwise ($x_3$) directions, and its wall-normal extent can be chosen symmetrically as $-1/2\le x_2\le1/2$. Velocity boundary conditions of $\bu=\pm\tfrac12\mathbf e_1$ at $x_2=\pm1/2$ drive the flow.

For the purpose of bounding mean dissipation, let all integrals be over $\Omega$, and define
\begin{equation}
\tilde\cE[\bu,\mc]=\frac{1}{\Rey} \int\left[ \beta|\nabla\bu|^2 + \frac{1-\beta}{2\Wi^2}\tr(\mc-\mI) \right]\dx,
\label{eq: diss}
\end{equation}
which \citeauthor{Chen_2026} show has the same infinite-time mean as a more standard definition of dissipation that they call $\cE$. The goal is to derive upper bounds on this mean among all possible flows---i.e., among all initial conditions. Bounds on infinite-time averages are derived by finding an integral functional $\LV[\bu,\mc]$ where, if $\LV$ is evaluated specifically along any $\bu(\bx,t)$ and $\mc(\bx,t)$ that solve the model~\cref{eq: model}, its infinite-time average is zero. For any such $\LV$ and any fields solving~\cref{eq: model}, mean dissipation can be bounded above by
\begin{align}
\label{eq: general sup}
\ov{ \tilde\cE} =\ov{ \tilde\cE+\LV } \le \sup_{\bu,\mc}\,(\tilde\cE+\LV)[\bu,\mc], \end{align}
where overlines denote an infinite-time average over $t>0$, and the supremum is over a class of $\bu(\bx)$ and $\mc(\bx)$ encompassing all possible instantaneous states of~\cref{eq: model}---i.e., the supremum is over sufficiently smooth divergence-free $\bu$ that satisfy the boundary conditions and $\mc$ that are positive definite everywhere. In order for~\cref{eq: general sup} to give valid bounds, the functional $\LV[\bu,\mc]$ must be chosen such that (1) $\ov{\LV}=0$ for all solutions to the model~\cref{eq: model}, so that the equality in~\cref{eq: general sup} holds, and (2) the supremum in~\cref{eq: general sup} is finite. 

The way to ensure $\ov{\LV}=0$ is to derive $\LV$ as the time derivative of a different `auxiliary functional' $V[\bu,\mc]$, where $V$ is time-independent but is considered along $(\bu,\mc)$ solving the model~\cref{eq: model}. Such $\LV$ is the Lie derivative of $V$ along the dynamics---denoted $\mathcal{L}_V$ by \citeauthor{Chen_2026}---and I give an example shortly. If one can further show that $V$ remains bounded for $t>0$ along each $\bu(\bx,t)$ and $\mc(\bx,t)$, then $\ov{\LV}=\ov{dV/dt}=0$. The usual way to ensure boundedness is to choose a $V$ functional that is bounded below for all instantaneous fields, and that is bounded above forward in time because it satisfies a differential inequality of the form $\LV\le d_1-d_2 V$ with $d_2>0$ (cf.\ Appendix C of \citeauthor{Chen_2026}). 

The simplest form of auxiliary functional for the model~\cref{eq: model} is a single integral that depends on $\bu$ and $\mc$ but not on their derivatives or the pressure:
\begin{equation}
\label{eq: V general}
V[\bu,\mc] = \int v(\bx,\bu,\mc)\,\dx,
\end{equation}
where the integrand $v$ is a chosen function mapping $\Omega\times\R^3\times\Sym^3_{++}$ to $\R$. The Lie derivative $\LV$ is found by taking the time derivative of $V$ along $\bu$ and $\mc$ that solve the model. Assuming all functions are smooth and integrable, one finds
\begin{gather}
\label{eq: dV/dt general}
\ddt V[\bu(\cdot,t),\mc(\cdot,t)] 
= \int\Bigg[\sum_{i=1}^3\frac{\partial v}{\partial u_i}\frac{\partial u_i}{\partial t} +
\sum_{j,k=1}^3\frac{\partial v}{\partial c_{jk}}\frac{\partial c_{jk}}{\partial t}\Bigg]\dx 
= \LV[\bu(\cdot,t),\mc(\cdot,t)], \\
\label{eq: LV general}
\LV[\bu,\mc] =
\int\Bigg[ \sum_{i=1}^3\frac{\partial v}{\partial u_i}\left(Q_i + L_i-\frac{\partial p}{\partial x_i}\right)+
\sum_{j,k=1}^3\frac{\partial v}{\partial c_{jk}}\left(\mathsf{Q}_{jk}+\mathsf{L}_{jk}\right)\Bigg]\dx,
\end{gather}
where the definition~\cref{eq: LV general} does not involve time, and indices $i$, $j$ and $k$ denote components of the vectors and tensors defined in~\cref{eq: model}. One should restrict $V$ to be invariant under all symmetries of the model since this does not worsen the resulting bounds, as explained for Newtonian plane Couette flow by \citet{Rajkotia-Zaheer_2026}. 

The main result that \citeauthor{Chen_2026} call Theorem 1, when reexpressed as a bound on $\tilde\cE$ and using the $\bu$ and $\mc$ variables, is proved with an auxiliary functional of the form
\begin{equation}
\label{eq: V}
V[\bu,\mc] = \int\left[\frac{a}{2}\left(|\bu-\zeta \mathbf e_1|^2+\frac{1-\beta}{\Rey\Wi}\tr\hspace{1pt}\mc\right)
- \frac{b}{2}\frac{1-\beta}{\Rey\Wi}\log\det\mc\right] \dx,
\end{equation}
for certain choices of the coefficients $a,b$ and the function $\zeta(x_2)$. They choose $a = 2/(1-\Wi)$ and a piecewise linear $\zeta$ whose slope is $O(\Rey/\beta)$ in the boundary layers and zero otherwise, and they implicitly fix $b=a-1$, which indeed gives finite bounds in a region of parameter space. Without loss of generality we can require $\zeta \mathbf e_1$ to satisfy the $\bu$ boundary conditions, in which case
\begin{multline}
\label{eq: LV}
\LV[\bu,\mc] = a\int \left[-\frac\beta\Rey|\nabla\bu|^2-\zeta'u_1u_2 
+\frac\beta\Rey\zeta'\frac{\partial u_1}{\partial x_2}\right]\dx \\
+ \frac{1-\beta}{2\Rey\Wi^2}\int\left[a\left(-\tr\hspace{1pt}\mc+2\Wi\zeta'\mathsf{c}_{12}+3\right) + b\big(3-\tr\hspace{1pt}\mc^{-1}\big)\right]\dx,
\end{multline}
where $\zeta'$ denotes the $x_2$ derivative. For this $\LV$ to give finite bounds in~\cref{eq: general sup}, the first and second integrals in~\cref{eq: LV} must be bounded above over admissible $\bu$ and $\mc$, respectively. In each integral this requires choosing $\zeta$ so that the negative first term dominates the sign-indefinite second term. This can be done for both integrals simultaneously only in a certain parameter regime, outside of which \citeauthor{Chen_2026} do not obtain bounds.

I will try to explain the role of each term in~\cref{eq: V}. The $|\bu-\zeta \mathbf e_1|^2$ term is a central part of the background method in general, although the symmetry-invariant velocity field $\zeta(x_2)\mathbf e_1$ takes a different form in systems with different symmetries. The quadratic part of $|\bu-\zeta \mathbf e_1|^2$ is proportional to kinetic energy, which is the only positive definite integral of $\bu$ that is conserved by the nonlinearity in three dimensions---i.e., for which the $Q_i$ and $p$ terms in~\cref{eq: LV general} sum to zero. This allows $V$ and $\LV$ to both be quadratic in $\bu$, rather than $\LV$ being cubic, so that there is a possibility for $V$ and $\LV$ to be bounded below and above, respectively. Although it might be possible to employ a $V$ that is unbounded below, this has not been done before, and I do not think it is possible among $V$ of the form~\cref{eq: V general}. Since the $\bu$ integral in $\LV$ is quadratic with a negative first term, it can remain bounded above if $\zeta$ is chosen so that this first term dominates the second. The construction of such $\zeta$, with boundary layers that thin as $\Rey\to\infty$, has been a key part of the background method since its inception. It might appear from~\cref{eq: LV} that $\zeta=0$ would suffice, but this choice does not satisfy the $\bu$ boundary conditions, so sign-indefinite boundary integrals would arise in~$\LV$.

In the Newtonian case, only the $|\bu-\zeta \mathbf e_1|^2$ term is needed in $V$. In the present case, this term contributes an unbounded $\mc\hspace{-2pt}:\hspace{-2pt}\nabla\bu$ term to $\LV$, which is cancelled by also including $\tr\hspace{1pt}\mc$ in $V$ with exactly the coefficient in~\cref{eq: V}. This form of $V$, with $a>0$ but possibly $b=0$, is the only known way to obtain finite bounds on the time average of $\tilde\cE$. If one uses the definition of dissipation that \citeauthor{Chen_2026} call $\cE$, which has the same time average as $\tilde\cE$ but differs by a term proportional to the integral of $\tr(\mc^{-1}-\mI)$, finite bounds require $b>0$ also, or an alternative term that similarly controls $\mc^{-1}$ in $\LV$.

Although the dependence of $V$ on $\bu$ is constrained just as strongly as in other fluid systems, its dependence on $\mc$ seems to have significant freedom that is yet to be explored. This freedom is partly due to $\mc$ being positive definite---e.g., functionals such as $\tr\hspace{1pt}\mc$ and $\det\mc$ are unbounded over all matrices but are bounded below over admissible $\mc$. The $a$ terms in~\cref{eq: V} suffice to give finite bounds in a certain parameter regime, but adding functions of $\mc$ in the integrand of $V$ can sharpen these bounds. The simplest $\mc$-dependent integrands to add are functions of $\det\mc$ because their integrals are conserved by the nonlinearity of the $\mc$ equation~\cref{eq: model}, so the terms they induce in $\LV$ do not contain $\bu$. One such possibility is the $-\log\det\mc$ term in~\cref{eq: V}. This term is natural in \citet{Chen_2026} because of their alternative expression $\cE$ for dissipation, but it is also familiar in convex optimization \citep{Boyd2004} as the standard barrier function for $\Sym^3_{++}$, meaning it approaches $\infty$ for matrices approaching the boundary of $\Sym^3_{++}$. Its Lie derivative has an integrand approaching $-\infty$ in this same limit, which prevents near-singular conformations from increasing the supremum in~\cref{eq: general sup}. In the future, one could employ more general functions of $\det\mc$, especially those for which the maximization~\cref{eq: general sup} remains concave in $(\bu,\mc)$.

The results of \citeauthor{Chen_2026} could be sharpened in several ways without abandoning $V$ of the integral form~\cref{eq: V general}. Within the ansatz~\cref{eq: V}, choices of $a$, $b$, and $\zeta$ could be refined, and they could be numerically optimized at various fixed parameter values. Then, one can try the same with a larger class of functions of $\det\mc$, rather than only $-\log\det\mc$. Further, because the Couette flow configuration is not isotropic, there is potential benefit to $\mc$ terms in $V$ that are anisotropic and/or depend on $x_2$. This would lead to terms in $\LV$ that mix $\bu$ and $\mc$, but these need not ruin the boundedness of $\LV$. Such mixed terms are present in Theorem 2 of \citeauthor{Chen_2026}, where the last term in $V$ is shifted by a constant matrix $\mC$ to become $-\log\det(\mc+\mC)$. One could generalize to nonconstant shifts $\mC(x_2)\in\Sym^3_{++}$ that are symmetry-invariant, which requires that $\mathsf{C}_{13}=\mathsf{C}_{23}=0$ while other components are even in $x_2$, although loss of concavity of $\LV$ may pose technical hurdles. All of these generalizations are likely to sharpen bounds at parameter values where \citeauthor{Chen_2026} obtained them, but I do not think they are enough to reach a much broader parameter regime.

A future direction that seems important but mathematically difficult is to obtain bounds on dissipation and other quantities that hold for all $\Rey$ at fixed $\Wi$, or even for all $\Wi$. The auxiliary functional~\cref{eq: V} from \citeauthor{Chen_2026} gives finite bounds at large $\Rey$ only if $\Wi/\beta\le O(\Rey^{-1})$. This parameter restriction is needed for the first terms to dominate the $\zeta'$ terms in both integrals of~\cref{eq: LV} simultaneously, and there is no known way to avoid such terms if $V$ is a single integral. This limitation seems more mathematical than physical and is analogous to limitations in fluid stability analysis \citep{Joseph1976}. To verify global stability using a Lyapunov functional that is a single integral, the only broadly applicable approach known is the `energy method'. The energy method's functional for Newtonian fluids is the kinetic energy of perturbations, for the same reason that the quadratic term of \cref{eq: V} must be kinetic energy. In many fluid models, the energy method verifies stability over a parameter range that is much smaller than the suspected true range. Verifying global stability beyond the energy method is possible if $V$ is generalized beyond a single integral to involve products of integrals \citep{Fuentes_2022, Darrow_2026}. Returning to the challenge at hand, I believe that auxiliary functionals involving similar products of integrals would enable upper bounds on dissipation for larger $\Wi$ at which the ansatz~\cref{eq: V} does not, at the expense of significant technicality. Such auxiliary functionals have already improved bounds on time averages for the related Kuramoto--Sivashinsky equation in one dimension \citep{Goluskin_2019}, and an application to the Navier--Stokes equations is a natural next step.

\begin{bmhead}[Acknowledgements]
The author thanks the editor, Jerome Neufeld, and the authors of the \citeauthor{Chen_2026} paper for feedback on a draft of this manuscript.
\end{bmhead}

\begin{bmhead}[Funding]
The author was supported by NSERC Discovery Grant award number RGPIN-2025-06823.
\end{bmhead}

\begin{bmhead}[Declaration of interests]
The author reports no conflict of interest.
\end{bmhead}

\begin{bmhead}[Use of AI tools]
No writing or scientific content in this manuscript was generated by AI tools. Some of my revisions to earlier drafts were prompted by critiques generated by the ChatGPT models Sol and Astra.
\end{bmhead}

\bibliography{main.bbl}

\begin{thebibliography}{9}
\expandafter\ifx\csname natexlab\endcsname\relax\def\natexlab#1{#1}\fi
\def\au#1{#1} \def\ed#1{#1} \def\yr#1{#1}\def\at#1{#1}\def\jt#1{\textit{#1}}
  \def\bt#1{#1}\def\bvol#1{\textbf{#1}} \def\vol#1{#1} \def\pg#1{#1}
  \def\publ#1{#1}\def\arxiv#1{#1}\def\org#1{#1}\def\st#1{\textit{#1}}

\bibitem[Boyd \& Vandenberghe(2004)]{Boyd2004}
{\sc \au{Boyd, S.} \& \au{Vandenberghe, L.}} \yr{2004} {\em Convex
  {{Optimization}}\/}.  \publ{Cambridge University Press}.

\bibitem[Chen {\em et~al.\/}(2026)Chen, Chernyshenko \& Wynn]{Chen_2026}
{\sc \au{Chen, H.~G.}, \au{Chernyshenko, S.~I.} \& \au{Wynn, A.}} \yr{2026}
  \at{Energy dissipation of {{Oldroyd-B}} fluids in plane {{Couette}} flow}.
  \jt{J. Fluid Mech.}  \bvol{1038},  \pg{A29}.

\bibitem[Darrow {\em et~al.\/}(2026)Darrow, Carlson \& Goluskin]{Darrow_2026}
{\sc \au{Darrow, D.}, \au{Carlson, E.} \& \au{Goluskin, D.}} \yr{2026}
  \at{Quartic {{Lyapunov}} functions for global fluid stability}.  \jt{J. Fluid
  Mech.}  \bvol{1049},  \pg{A10}.

\bibitem[Doering \& Constantin(1992)]{Doering1992}
{\sc \au{Doering, C.~R.} \& \au{Constantin, P.}} \yr{1992}  \at{Energy
  dissipation in shear driven turbulence}.  \jt{Phys. Rev. Lett.}  \bvol{69},
  \pg{1648--1651}.

\bibitem[Fantuzzi {\em et~al.\/}(2022)Fantuzzi, Arslan \& Wynn]{Fantuzzi_2022b}
{\sc \au{Fantuzzi, G.}, \au{Arslan, A.} \& \au{Wynn, A.}} \yr{2022}  \at{The
  background method: {{Theory}} and computations}.  \jt{Philos. Trans. R. Soc.
  A}  \bvol{380},  \pg{20210038}.

\bibitem[Fuentes {\em et~al.\/}(2022)Fuentes, Goluskin \&
  Chernyshenko]{Fuentes_2022}
{\sc \au{Fuentes, F.}, \au{Goluskin, D.} \& \au{Chernyshenko, S.}} \yr{2022}
  \at{Global stability of fluid flows despite transient growth of energy}.
  \jt{Phys. Rev. Lett.}  \bvol{128},  \pg{204502}.

\bibitem[Goluskin \& Fantuzzi(2019)]{Goluskin_2019}
{\sc \au{Goluskin, D.} \& \au{Fantuzzi, G.}} \yr{2019}  \at{Bounds on mean
  energy in the {{Kuramoto--Sivashinsky}} equation computed using semidefinite
  programming}.  \jt{Nonlinearity}  \bvol{32},  \pg{1705--1730}.

\bibitem[Joseph(1976)]{Joseph1976}
{\sc \au{Joseph, D.~D.}} \yr{1976} {\em Stability of Fluid Motions {{I-II}}\/}.
   \publ{Springer-Verlag}.

\bibitem[{Rajkotia-Zaheer} \& Goluskin(2026)]{Rajkotia-Zaheer_2026}
{\sc \au{{Rajkotia-Zaheer}, F.} \& \au{Goluskin, D.}} \yr{2026}  \at{Bounds on
  dissipation in three-dimensional planar shear flows: Reduction to
  two-dimensional problems}.  \jt{J. Fluid Mech.}  \bvol{1026},  \pg{A8}.

\end{thebibliography}

\end{document}